\pdfoutput=1
\documentclass[conference]{IEEEtran}
\usepackage[utf8]{inputenc}
\usepackage[T1]{fontenc}
\usepackage{cite}
\usepackage{amsmath,amssymb,amsfonts}
\usepackage{textcomp}
\usepackage{booktabs}
\usepackage{tabularx}
\usepackage{array}
\usepackage{graphicx}
\usepackage{placeins}
\usepackage{bm}
\usepackage{url}
\newcommand{\sys}{VLA-PIM}

\providecommand{\texorpdfstring}[2]{#1}

\begin{document}
\title{VLA-PIM: LPDDR-PIM Architecture-Dataflow Co-Design for Heterogeneous Acceleration \texorpdfstring{\\}{ } of Edge VLA Inference}
\author{\IEEEauthorblockN{Xinyao Wang, Shiyu Huang, Xueqi Li, Qi Liu, Shirui Zhao, Hongyi Wang, and Yuan Xie}}
\maketitle

\begin{abstract}
Vision-Language-Action (VLA) models are central to embodied AI, but strict real-time inference on resource-constrained edge platforms remains challenging. A typical VLA model cascades a relatively compute-intensive Vision-Language Model (VLM) and a memory-bound Action Expert (AE). While VLM and AE support asynchronous parallelism algorithmically, running them concurrently via dual streams on a single GPU yields negligible speedup, motivating heterogeneous hardware.

In this work, we propose VLA-PIM, a heterogeneous architecture--dataflow co-design that pairs a GPU with LPDDR5X Processing-in-Memory (PIM) for edge VLA inference. VLA-PIM uses rank-level partitioning to co-execute the VLM on the GPU and the AE on LPDDR-PIM. However, shared-bus contention limits GPU--PIM concurrency, as conventional PIM execution leaves fragmented idle windows on the data (DQ) bus and heavily occupies it with frequent inter-rank data transfers. To resolve this, we co-design an input-preloading microarchitecture and a DQ-aware dataflow, increasing the bus cycles available to the GPU by 34\%. Evaluation combining Ramulator-based cycle-accurate simulation and NVIDIA Thor measurements demonstrates a $1.82\times$ speedup and a $2.52\times$ energy reduction over a serial GPU baseline. Our code will be open-sourced upon publication.

\end{abstract}

\section{Introduction}
\label{sec:introduction}

Vision-Language-Action (VLA) models have become a core paradigm for general-purpose embodied AI by mapping multimodal perceptions and language instructions into robot actions. However, practical VLA deployment faces severe challenges. While VLA inference must meet strict real-time constraints to avoid task failure, the physical limits of robots restrict deployment to edge platforms with constrained power, compute, and memory bandwidth, such as the LPDDR-equipped NVIDIA Orin and Thor. Taking the representative $\pi_{0.5}$ model~\cite{pi05} as an example, its inference latency on NVIDIA Thor reaches about $141\,\mathrm{ms}$ ($7\,\mathrm{Hz}$), limiting the robot's control frequency.

\begin{figure}[!tb]
\centering
\includegraphics[width=\columnwidth,height=.69398\columnwidth,keepaspectratio,pagebox=cropbox]{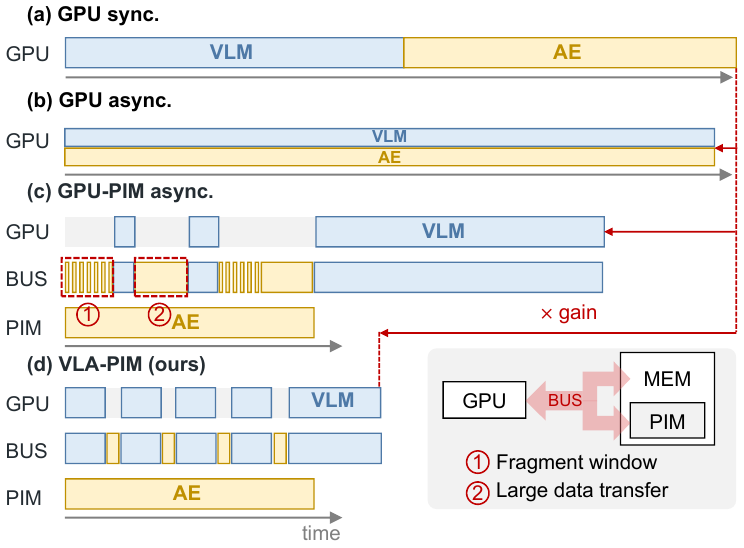}
\caption{VLA execution paradigms.
(a) Serial GPU.
(b) Dual-stream GPU.
(c) Conventional GPU--PIM.
(d) Our VLA-PIM. BUS denotes the shared C/A and DQ buses.}

\label{fig:intro-overlap}
\end{figure}

From a workload perspective, VLA models show heterogeneity in computation and memory access~\cite{vla_perf}. A typical VLA model cascades a Vision-Language Model (VLM) and an Action Expert (AE), with an execution time ratio of about 1:1 to 1:2 (\textbf{Fig.~\ref{fig:intro-overlap}(a)}). As embodied robot control dictates single-batch inference, the large difference in input token lengths between the two networks leads to distinct operational intensities (OI). Profiling on NVIDIA Thor shows that the AE is severely memory-bound, while the VLM lies near the boundary between the compute- and memory-bound regions (Section~\ref{sec:background-a}). Although recent works decouple sequential VLM--AE execution into asynchronous parallel execution to hide latency~\cite{vla_xpu,ravel}, single-GPU concurrency fails to exploit this algorithmic parallelism because streaming the AE saturates off-chip memory bandwidth, achieving only a $1.03\times$ speedup via dual-stream execution on NVIDIA Thor (\textbf{Fig.~\ref{fig:intro-overlap}(b)}).

Achieving effective VLM--AE parallelism for such heterogeneous workloads requires heterogeneous hardware. DRAM Processing-in-Memory (PIM)~\cite{rowclone,ambit,fimdram,upmem_prism} can efficiently accelerate memory-bound workloads by computing near the memory arrays. Therefore, replacing the edge GPU's standard LPDDR with LPDDR-PIM offers an attractive heterogeneous solution: LPDDR-PIM can supply main-memory data to the GPU for VLM execution while concurrently computing the memory-bound AE in memory to hide latency.

However, because GPU memory accesses and PIM transfers share the same command/address (C/A) and data (DQ) buses of the LPDDR interface, efficient GPU--PIM concurrency is severely limited by shared-bus contention (\textbf{Fig.~\ref{fig:intro-overlap}(c)}). This contention stems from two main aspects. First, PIM's streaming input and execution leave highly fragmented bus idle windows. Overly short windows cannot accommodate complete GPU memory accesses, while fragmented windows force frequent PIM-to-GPU rank switching, incurring high turnaround overhead. Second, massive inter-rank PIM data movement heavily occupies the bus. Specifically, executing the AE on PIM involves matrix transposition, data rearrangement, broadcast, and partial-sum reduction, all of which require frequent inter-rank communication.

Prior GPU--PIM coordination techniques cannot resolve this contention under edge LPDDR constraints. Some designs (e.g., AHASD and LP-Spec~\cite{ahasd,lp_spec}) add cross-rank global schedulers and memory controllers (MCs) that rely on a \emph{logic die}, which is absent in commercial LPDDR and Samsung's LPDDR-PIM~\cite{samsung_lpddr5x_pim}. Other designs that invasively modify bank circuits on the DRAM die for concurrent access and computation (e.g., NeuPIMs~\cite{neupims}) incur prohibitive area overhead, over $10\times$ higher than logic-die implementations~\cite{sangam,devaux}.

In this work, we present VLA-PIM (\textbf{Fig.~\ref{fig:intro-overlap}(d)}), the first heterogeneous GPU-LPDDR5X-PIM system that accelerates edge VLA inference through architecture--dataflow co-design. Specifically, VLA-PIM employs rank-level partitioning to isolate memory resources between GPU accesses and PIM computation (Section~\ref{sec:architecture-a}). Furthermore, an input-preloading microarchitecture (Section~\ref{sec:architecture-b}) and a DQ-aware dataflow (Section~\ref{sec:dataflow-a}) mitigate shared-bus contention, effectively overlapping AE computation with VLM execution. Notably, VLA-PIM requires neither a \emph{logic die} nor invasive bank modifications while matching the compute budgets of Samsung's LPDDR-PIM, ensuring practical hardware feasibility. Our contributions are summarized as follows:

\begin{itemize}
\item We characterize the distinct OI of the VLM and AE, and introduce a heterogeneous execution paradigm that runs the VLM on the GPU and the AE on PIM in parallel.
\item We propose the VLA-PIM architecture, which employs rank-level resource partitioning to isolate GPU memory accesses for the VLM from in-memory PIM execution for the AE with minimal hardware overhead.
\item We design an input-preloading microarchitecture to eliminate fragmented bus windows, alongside a DQ-aware dataflow to minimize inter-rank traffic on the shared bus.
\end{itemize}

We build a Ramulator-based cycle-accurate simulator~\cite{ramulator2} to evaluate VLA-PIM, demonstrating a $1.82\times$ speedup and a $2.52\times$ energy reduction over a GPU baseline.

\FloatBarrier
\section{Background and Motivation}
\label{sec:background}

\subsection{Characteristics and Bottlenecks of Asynchronous VLAs}
\label{sec:background-a}
\begin{figure}[!tb]
\centering
\includegraphics[width=\columnwidth]{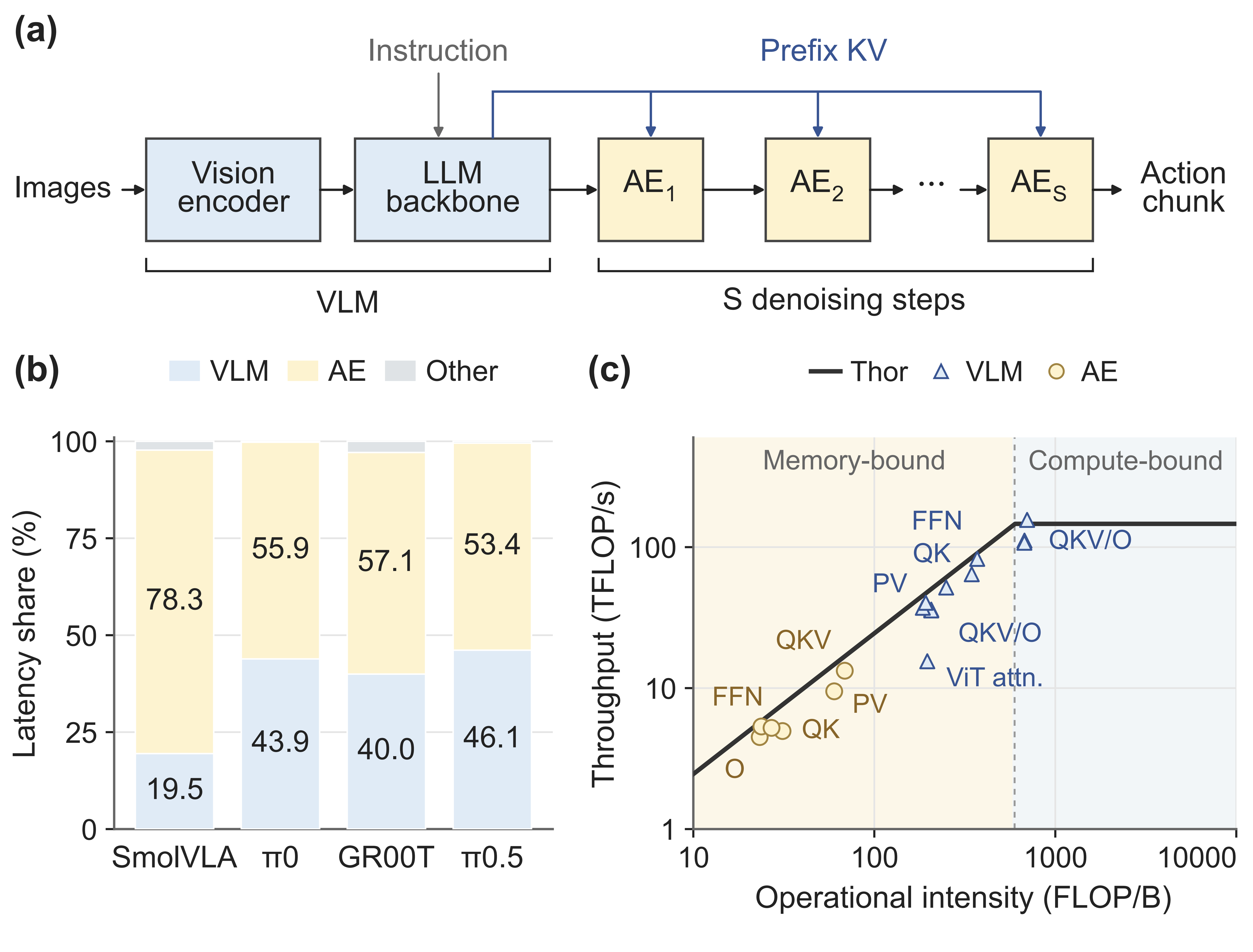}
\caption{VLA workload characteristics. (a) VLM--AE execution flow. (b) Latency breakdown across VLA models~\cite{smolvla,pi0,gr00t_n17,pi05}. (c) Thor Roofline for VLA operators.}
\label{fig:vla-characterization}
\end{figure}

VLA models, such as $\pi_{0.5}$, typically combine a VLM with an AE. The VLM encodes images and text instructions, and the AE reuses this context to generate action chunks through multi-step denoising (\textbf{Fig.~\ref{fig:vla-characterization}(a)}). However, the high overall inference latency (\textbf{Fig.~\ref{fig:vla-characterization}(b)}) severely constrains the system's control frequency~\cite{edgevla}. To improve throughput, recent approaches adopt asynchronous pipelining, in which the AE generates actions from a cached context while the VLM concurrently processes new observations. Ideally, this two-stage pipeline reduces the per-step latency from the sum of both stages to the latency of the slower stage.

In practice, however, executing both stages concurrently on edge GPUs yields little speedup: on NVIDIA Thor, even with \texttt{torch.compile} enabled, dual-stream execution only reduces latency from $141.29\,\mathrm{ms}$ to $137.07\,\mathrm{ms}$ ($1.03\times$). This stems from the limited off-chip memory bandwidth of edge platforms~\cite{eaglevla}. In the Roofline analysis~\cite{roofline} on Thor (\textbf{Fig.~\ref{fig:vla-characterization}(c)}), the AE has low OI and lies below the ridge point because it processes few action tokens per denoising step. The VLM processes more visual and text tokens and operates near the ridge point, yet most of its operators remain memory-bound. Consequently, concurrent execution causes off-chip bandwidth contention, preventing effective latency hiding.

This motivates heterogeneous hardware: PIM's high internal bandwidth and moderate compute match the memory-bound AE, whereas the higher-OI VLM suits the GPU. We therefore offload the AE's linear layers to PIM, which accesses weights and the key-value (KV) cache inside the banks and preserves the external DQ bus for the VLM on the GPU.

\begin{figure*}[!t]
\centering
\includegraphics[width=\textwidth,pagebox=cropbox]{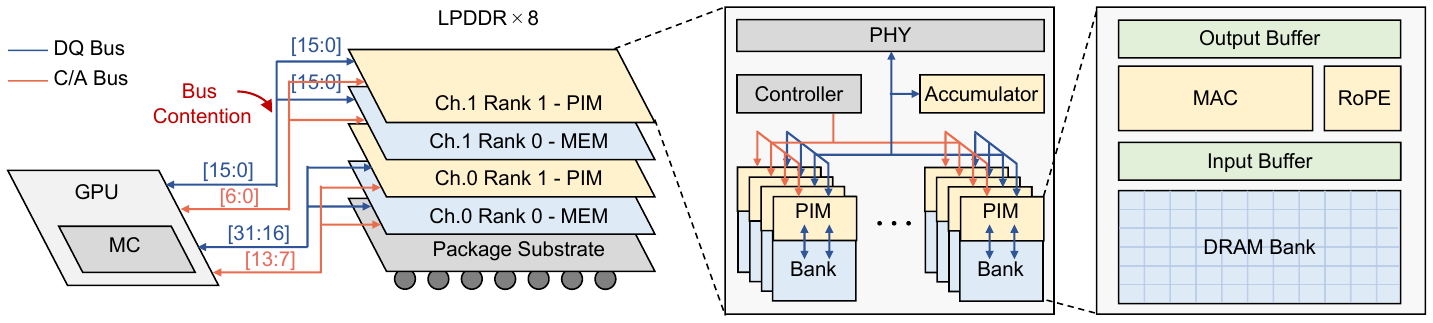}
\caption{Overview of VLA-PIM architecture. MC: Memory Controller.}
\label{fig:system-overview}
\end{figure*}

\subsection{LPDDR-PIM for Edge Inference}
\label{sec:background-b}
LPDDR features low power consumption suited for edge platforms and serves as the main memory in systems such as NVIDIA Orin and Thor~\cite{micron_lpddr}. To accelerate memory-bound workloads, LPDDR-PIM integrates processing units directly within the DRAM die. For example, Samsung's LPDDR5X-PIM places a processing unit next to each memory bank~\cite{samsung_lpddr5x_pim} to execute operations directly beside local row buffers. Operating across all banks in parallel, PIM utilizes the high aggregate internal bandwidth and eliminates weight transfers over the external memory bus.

An LPDDR device is hierarchically organized into channels, ranks, and banks. Each channel provides independent C/A and DQ buses. Within a channel, multiple ranks are selected via individual chip-select (CS) signals, and each rank comprises multiple banks that contain the storage arrays and row buffers.

This physical organization enables rank-level partitioning for heterogeneous execution. Specifically, mapping AE computation and VLM memory accesses to separate ranks allows PIM units to compute directly on their local banks while all channels remain available to serve standard GPU requests. However, ranks within the same channel still share the external C/A and DQ buses, requiring careful coordination of GPU traffic and PIM transfers to avoid interface contention.

\subsection{Challenges of Sharing the LPDDR Bus}
\label{sec:background-c}
Sharing external C/A and DQ buses among ranks within the same channel severely degrades effective GPU bandwidth: during AE execution, PIM bus occupancy leaves only 56.50\% of bus cycles available to the GPU. Specifically, this degradation stems from two communication bottlenecks.

\textbf{Fragmented access windows.} Due to the small local input buffers in PIM units, conventional designs stream inputs over the DQ bus~\cite{samsung_lpddr5x_pim}. Alternating between input transfers and computation splits the DQ bus into short, scattered idle gaps. These gaps are often too brief to amortize cross-rank switching and read/write (R/W) turnaround overheads or to sustain full GPU burst transfers, resulting in low bus utilization. Consolidating PIM transfers is therefore necessary to preserve contiguous access windows for the GPU.

\textbf{Communication overhead from data mapping.} While intra-rank broadcasts stay local, cross-rank exchanges must pass through the host MC over the DQ bus. How tensors are partitioned and where operators run therefore determine external DQ traffic. For example, splitting attention along the feature dimension requires cross-rank reduction of partial results, while offloading rotary position embedding (RoPE)~\cite{roformer} to the GPU forces $Q$ and $K$ tensors to move back and forth at every denoising step. These repeated transfers add AE latency and consume VLM bandwidth, calling for a DQ-aware dataflow that jointly optimizes data layouts and operator placement.

Existing PIM designs address bus contention by modifying the memory hardware. For instance, NeuPIMs adds dual row buffers inside each bank~\cite{neupims}, while LP-Spec introduces a near-data MC with separate command paths and buffers~\cite{lp_spec}. However, these approaches do not apply to standard LPDDR interfaces that retain conventional row buffers and shared C/A and DQ buses.

Following a low-overhead design principle, we introduce VLA-PIM without adding a logic die, retaining conventional row-buffer organizations and shared C/A and DQ interfaces with only lightweight extensions to the local PIM datapath. Building on rank-level partitioning, VLA-PIM combines an input-preloading microarchitecture with a DQ-aware dataflow to minimize external data transfers and preserve contiguous bus access windows for the GPU.

\FloatBarrier
\section{Architecture Design}
\label{sec:architecture}
\subsection{System Overview}
\label{sec:architecture-a}
\sys{} is a GPU-LPDDR5X-PIM heterogeneous system enabling efficient parallel VLA inference, whose overall architecture is illustrated in \textbf{Fig.~\ref{fig:system-overview}}. The GPU is responsible for executing the VLM, as well as the AE's non-linear operators (e.g., normalization and softmax), while the PIM handles the linear operators of the AE and performs RoPE locally.

\sys{} is configured with eight LPDDR5X-8533 packages (e.g., Micron MT62F2G32D4DS). Each package features a quad-die, dual-channel, and dual-rank architecture, collectively providing 16 independent x16 channels with a peak bandwidth of $273\,\mathrm{GB/s}$. Each PIM rank comprises four bank groups (BGs), with four banks per BG. Each bank is equipped with a $16\times$BF16 multiply-accumulate (MAC) unit (with FP32 accumulation) and a dedicated RoPE unit, alongside a $1\,\mathrm{KiB}$ input buffer and a $2\,\mathrm{KiB}$ output buffer. BG- and rank-level accumulators hierarchically aggregate partial sums. Each package thus delivers $273\,\mathrm{GFLOPS}$ of BF16 compute, compared with $307\,\mathrm{GFLOPS}$ for Samsung LPDDR5X-PIM with its INT8 throughput converted to BF16-equivalent.

\begin{figure}[!tb]
\centering
\includegraphics[width=\columnwidth,pagebox=cropbox]{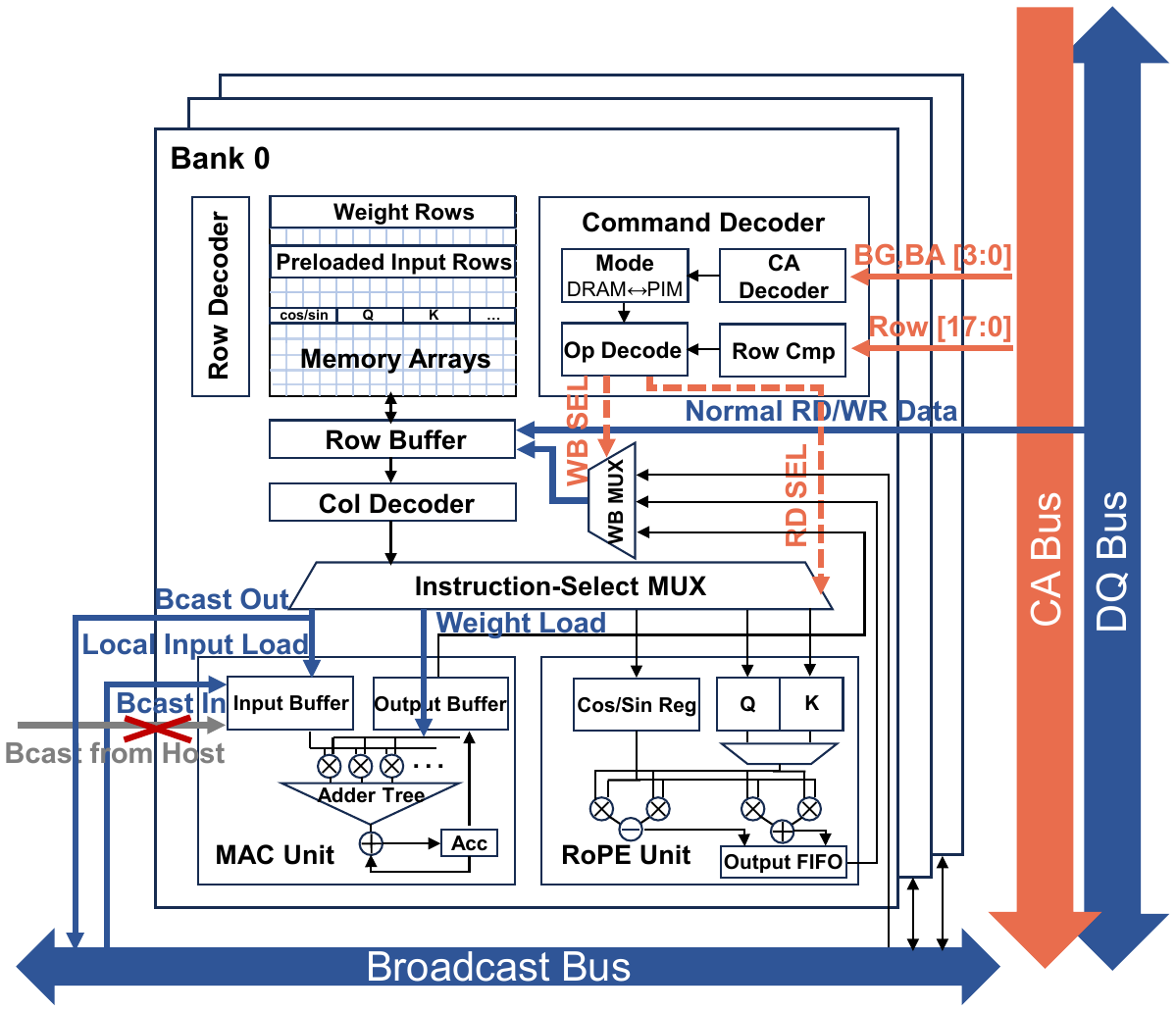}
\caption{VLA-PIM bank-level microarchitecture and dataflow.}
\label{fig:microarchitecture}
\end{figure}

\subsection{Input-Preloading Microarchitecture}
\label{sec:architecture-b}
Existing LPDDR-PIM designs stream inputs from the host, so the DQ bus remains intermittently occupied throughout operator execution. This conflicts with the frequent rank switching in \sys{}. LPDDR supports rank switching in two ways: keeping the data clock (WCK) synchronized on both ranks, which wastes power on an idle high-frequency clock, or resynchronizing on demand, which lengthens switching latency. Either way, cross-rank timing and bus R/W turnaround constraints still apply.

Let $X$, $Y$, and $Z\in\{\mathrm{RD},\mathrm{WR}\}$ denote the preceding PIM access, the interleaved GPU access, and the subsequent PIM access, respectively. The minimum DQ gap needed to fit one GPU access between two adjacent PIM data bursts is
\begin{equation}
t_{X-Y-Z}=t_{XY}+t_{YZ}+L_Z-L_X-\frac{BL}{n_{\min}}
\label{eq:pim-gpu-pim-gap}
\end{equation}
where $L_{\mathrm{RD}}=RL$, $L_{\mathrm{WR}}=WL$, and $t_{XY}$ is the minimum cross-rank command interval for $X\rightarrow Y$ in clock cycles (CK). For our LPDDR5X-8533 configuration ($RL=23$, $WL=12$, $BL/n_{\min}=2$), we consider two cases:

\textbf{Both ranks keep WCK synchronized.} $t_{XY}$ is set by cross-rank column command timing and R/W turnaround, yielding $t_{X-Y-Z}$ of $4$--$14\,\mathrm{CK}$ depending on the R/W combination.

\textbf{The target rank needs WCK resynchronization.} A CAS (\texttt{WS\_RD}/\texttt{WS\_WR}) command must first resynchronize the target rank, so $t_{XY}$ depends on the completion of the preceding transfer, the WCK postamble, and the synchronization preparation time:

\begingroup
\small
\medmuskip=2mu
\thickmuskip=3mu
\begin{equation}
t_{XY}=L_X+\tfrac{BL}{n_{\max}}
+\left\lceil\tfrac{t_{\mathrm{WCKPST}}-0.5t_{\mathrm{WCK}}}{t_{\mathrm{CK}}}\right\rceil
-\tfrac{t_{\mathrm{WCKENL\_}Y}}{t_{\mathrm{CK}}}+1
\label{eq:rank-resync-command-gap}
\end{equation}
\endgroup
where $t_{\mathrm{WCKPST}}$ is the WCK postamble, $t_{\mathrm{WCKENL\_}Y}$ is the synchronization preparation latency for the read or write, and the trailing $1\,\mathrm{CK}$ is the interval between the CAS command and the following RD/WR. In this case, $t_{X-Y-Z}$ grows to $24$--$40\,\mathrm{CK}$.

Ramulator simulation of streaming inputs, even with WCK synchronization maintained, shows that about $50.6\%$ of the gaps between adjacent PIM data bursts are too narrow for a single GPU read or write. Exploiting the remaining gaps would require the MC to perform data-bus slot-reservation arbitration, predicting from the R/W direction and data return timing whether a GPU burst fits each window, which substantially complicates the arbitration logic.

To suit rank-level partitioning, \sys{} adds a direct datapath from the row buffer to the input buffer in each bank, enabling input preloading (\textbf{Fig.~\ref{fig:microarchitecture}}). Concentrating input transfers at the start of each operator frees the DQ bus for the GPU throughout PIM computation, giving it a long, contiguous access window. Because the fragmented gaps merge into a single window, the MC no longer needs fine-grained arbitration.
\begin{table}[!t]
\caption{BG/BA Opcodes of RD/WR in PIM Mode}
\label{tab:isa}
\centering
\footnotesize
\setlength{\tabcolsep}{2.5pt}
\renewcommand{\arraystretch}{0.82}
\setlength{\aboverulesep}{1pt}
\setlength{\belowrulesep}{1pt}
\begin{tabularx}{\columnwidth}{@{}ccl>{\raggedright\arraybackslash}X@{}}
\toprule
\textbf{BG/BA} & \textbf{Cmd.} & \textbf{Operation} & \textbf{Function} \\
\midrule
0000 & RD & \texttt{MAC} & Accumulate MAC result \\
0001 & RD & \texttt{MAC\_INIT} & Initialize accumulator \\
0010 & RD & \texttt{MAC\_RED} & Multi-MAC reduction (reserved) \\
0011 & RD & \texttt{MAC\_INIT\_RED} & Single-MAC dot product + reduction \\
0100 & RD & \texttt{MAC\_INIT\_RED} & Dot/reduce; K BF16 lanes 0--7 \\
0101 & RD & \texttt{MAC\_INIT\_RED} & Dot/reduce; K BF16 lanes 8--15 \\
0110 & RD & \texttt{RD\_ROPE} & Load sin/cos into RoPE registers \\
0111 & RD & \texttt{RD\_ROPE\_Q} & Load and rotate Q \\
1000 & RD & \texttt{RD\_ROPE\_K} & Load and rotate K \\
\midrule
0000 & WR & \texttt{WB\_ACC} & Store accumulator to DRAM \\
0001 & WR & \texttt{WB\_MAC} & MAC bypass to DRAM (reserved) \\
0011 & WR & \texttt{WB\_OBUF} & Store output buffer to DRAM \\
\bottomrule
\end{tabularx}
\par\smallskip
\parbox{\columnwidth}{\scriptsize\mbox{\textit{RD Command:} \texttt{RD16}\,|\,\texttt{BG[1:0]}\,|\,\texttt{BA[1:0]}\,|\,Column Address \texttt{C[5:0]}\,|\,\texttt{AP}}}
\end{table}

A remaining concern is whether PIM commands on the shared C/A bus interfere with GPU accesses. Since AE linear operators are dominated by skinny GEMMs, a single RD command drives MAC operations for $M$ input rows, keeping PIM command density low. With input preloading, the PIM rank uses only about $13.5\%$ of the C/A bus during the computation window, when it does not occupy the DQ bus. Even if C/A conflicts delay GPU commands, total latency rises by only $0.51\%$, so C/A contention is negligible.

\begin{figure}[!t]
\centering
\includegraphics[width=\columnwidth]{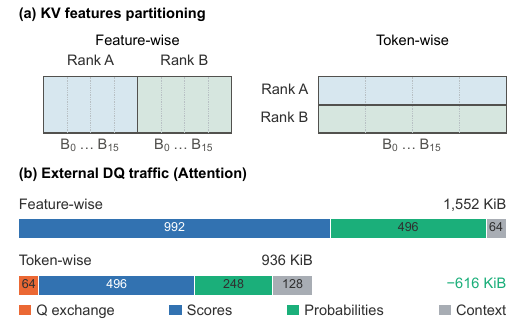}
\caption{KV partitioning and external DQ traffic.
(a) Feature-wise and token-wise KV partitioning.
(b) Corresponding external DQ traffic.}
\label{fig:layout-dq}
\end{figure}

\begin{figure*}[!t]
\centering
\includegraphics[width=\textwidth]{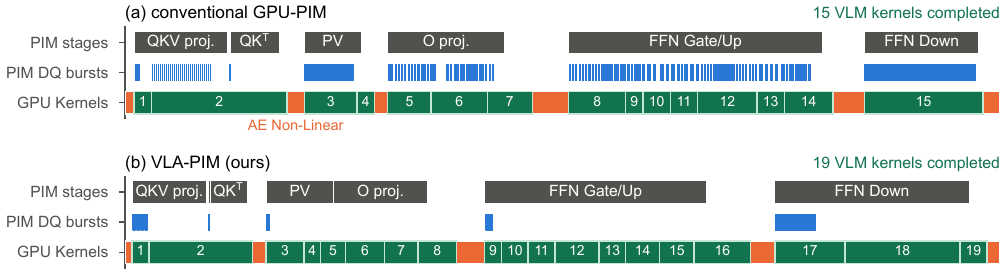}
\caption{GPU--PIM co-scheduling.
(a) Conventional GPU--PIM.
(b) VLA-PIM (ours).}
\label{fig:timeline}
\end{figure*}

\subsection{PIM Command Interface and ISA Extension}
\label{sec:architecture-c}

\sys{} extends the JEDEC LPDDR5X command set~\cite{jedec_lpddr5} with a dedicated PIM mode, supported by a memory-side command decode state machine and a custom ISA. During LPDDR initialization, the host uses Mode Register Write (MRW) commands to configure functional rows, including a mode-switching row and an input-buffer row. The MC then switches a rank between DRAM and PIM modes simply by issuing an ACT to the mode-switching row.

In PIM mode, each RD/WR command executes on all 16 banks simultaneously, freeing the four address bits normally used for BG and bank (BA) selection. \sys{} repurposes these bits to encode the computation type (Table~\ref{tab:isa}) and the source module whose results are written back to the DRAM array. Because all extended commands preserve JEDEC timing constraints and pin semantics, the interface remains compatible with standard MCs.
\FloatBarrier
\section{Dataflow and Scheduling}
\label{sec:dataflow}
\subsection{DQ-Aware Dataflow: Data Layout and In-Bank RoPE}
\label{sec:dataflow-a}
Because the GPU and PIM share each channel's interface, the AE's data layout also determines DQ contention with the GPU. \sys{} therefore minimizes the AE's external DQ demand under compute and capacity constraints.

Attention tensors can be partitioned across ranks feature-wise, where each rank stores all tokens but half of the feature dimensions, or token-wise, where each rank stores half of the tokens with all feature dimensions. Communication cost in LPDDR-PIM is hierarchical. Intra-rank communication bypasses the DQ bus: inputs are written to all banks at once through the broadcast datapath, and partial sums are reduced by the on-chip adder tree. Inter-rank communication, in contrast, consumes external DQ bandwidth, because without a logic die, cross-rank duplication and reduction must be routed through the MC.

An efficient layout should therefore keep the reduction dimension within a rank and partition only independent dimensions across ranks (\textbf{Fig.~\ref{fig:layout-dq}(a)}). Based on the resulting external DQ traffic, \sys{} adopts the token-wise layout. For attention, it lowers the external DQ traffic per layer and denoising step from $1552\,\mathrm{KiB}$ to $936\,\mathrm{KiB}$, a $39.7\%$ reduction (\textbf{Fig.~\ref{fig:layout-dq}(b)}).

The prefix and suffix KV in the AE also have different lifetimes. The prefix KV is generated once by the VLM and stays read-only across all 10 denoising steps, so its RoPE is applied in the VLM forward pass at no denoising cost. The suffix KV is recomputed from $x_t$ in every layer and step, so its RoPE recurs across 10 steps and 18 layers; running it on the GPU would move Q/K back and forth over the DQ bus. Since RoPE's sine and cosine depend only on the position ID, \sys{} precomputes them into static BF16 lookup tables in the DRAM arrays. Because RoPE needs only MACs between adjacent element pairs, a pair-major feature mapping keeps each pair in one bank for in-place rotation. In-bank RoPE removes another $128\,\mathrm{KiB}$ per layer and step ($2.1\%$), cutting the AE's total DQ traffic from $6096\,\mathrm{KiB}$ to $5224\,\mathrm{KiB}$, a $14.3\%$ reduction.

\subsection{GPU--PIM Co-Scheduling}
\label{sec:dataflow-b}
Building on the input-preloading microarchitecture and the DQ-aware dataflow, \sys{} enables parallel execution through GPU--PIM co-scheduling. Rather than arbitrating individual memory requests, it assigns DQ bus ownership to the GPU or the PIM at kernel granularity. This coarse-grained allocation avoids the complex arbitration, frequent rank switching, and bus turnaround latency caused by interleaving host and PIM commands. \textbf{Fig.~\ref{fig:timeline}} shows the execution sequence within one denoising step.

For $\pi_{0.5}$ with WCK resynchronized at every rank switch, combining all the above techniques reduces the total number of cross-rank switches from $11.845$ million to $28.8$ thousand ($411\times$ fewer) and increases the fraction of the DQ bus occupied by the GPU during PIM computation by $34\%$. Together, these effects improve both speedup and energy efficiency.

\begin{figure*}[!t]
\centering
\includegraphics[width=\textwidth]{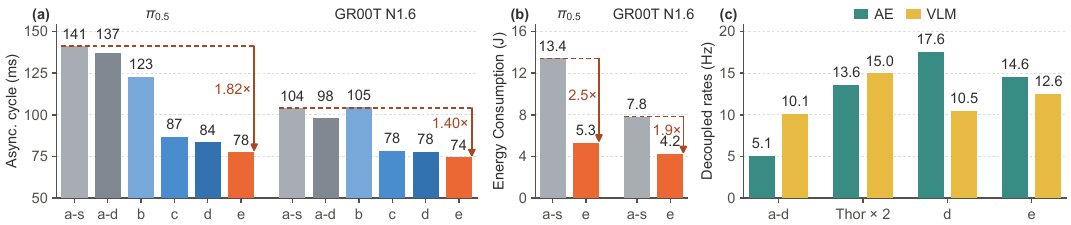}
\caption{(a) Asynchronous inference cycle time for $\pi_{0.5}$ and GR00T N1.6.
(b) Energy per AE chunk on Thor (measured) and VLA-PIM (estimated).
(c) AE chunk and VLM KV-cache refresh rates under decoupled execution for $\pi_{0.5}$.
\textbf{a-s} runs the VLM and AE serially on one Thor GPU. \textbf{a-d} uses two CUDA streams on one Thor GPU.
\textbf{b} offloads AE linear operators to PIM. \textbf{c} adds rank-partitioned GPU--PIM concurrency.
\textbf{d} adds a DQ-aware data layout with streaming inputs. \textbf{e} adds input preloading (full VLA-PIM).
\textbf{Thor~$\times$~2} uses one GPU each for the VLM and AE.}
\label{fig:evaluation-summary}
\end{figure*}

\section{Evaluation}
\label{sec:evaluation}
\subsection{Experimental Setup}
\label{sec:evaluation-a}
We evaluate \sys{} by combining NVIDIA Thor measurements with cycle-accurate PIM simulation in Ramulator2. On Thor, we profile $\pi_{0.5}$ using OpenPI's PyTorch implementation~\cite{openpi} (BF16, batch size~1, $H=16$, 10 denoising steps, three camera views, 200 text tokens) and GR00T N1.6~\cite{gr00t_n16} (three $640\times480$ views, $H=15$, 4 denoising steps), obtaining each VLM kernel's duration and DRAM traffic and the latency of the AE's non-linear operators. For $\pi_{0.5}$, we use the multi-head attention (MHA) variant MHA8 instead of the default multi-query attention (MQA); MHA offers greater modeling capacity but multiplies KV-cache traffic~\cite{mqa}. Even so, \sys{} ($77.68\,\mathrm{ms}$ per cycle) outperforms the single-GPU baselines running MQA ($118.00\,\mathrm{ms}$ serial, $117.15\,\mathrm{ms}$ dual-stream). Our simulator replays each VLM kernel's DRAM traffic through the same MC as the PIM commands, and a kernel completes at the later of its measured duration and its last memory access. DRAM timing follows the LPDDR5X-8533 speed bin of JESD209-5C.

We compare against four execution modes on Thor. The two coupled modes run, per cycle, one VLM pass on the current frame and one AE chunk from the previous frame's KV cache: \textit{single-GPU serial} executes them back-to-back ($141.29\,\mathrm{ms}$), and \textit{single-GPU dual-stream} overlaps them on two CUDA streams of one Thor ($137.07\,\mathrm{ms}$). The two decoupled modes run the VLM and the AE as independent loops, with the AE always using the latest KV cache: \textit{decoupled dual-stream} shares one Thor, whereas \textit{two-GPU} gives each loop a dedicated Thor. Sections~\ref{sec:evaluation-b} and~\ref{sec:evaluation-c} use the coupled and decoupled modes, respectively.

Each PIM bank adds a $1\,\mathrm{KiB}$ input buffer, a $2\,\mathrm{KiB}$ output buffer, a MAC unit, a RoPE unit, and the row-buffer-to-input-buffer broadcast path. We synthesize these modules with Synopsys Design Compiler in the 7~nm ASAP7 PDK~\cite{asap7} and scale them to a 1z-nm DRAM process, which is about $10\times$ less dense than a logic process of the same feature size~\cite{attacc}. With 16 PIM banks per die, the added logic occupies $12.25\,\mathrm{mm}^{2}$, or $20.11\%$ of a $60.92\,\mathrm{mm}^{2}$ 16~Gb LPDDR5 die~\cite{lp_spec}.

\subsection{Overall Performance}
\label{sec:evaluation-b}
We report the inference cycle, i.e., the interval between consecutive AE outputs: the standalone VLM and AE times minus the time saved by concurrency.

The full \sys{} design shortens the inference cycle of $\pi_{0.5}$ to $77.68\,\mathrm{ms}$ ($12.87\,\mathrm{Hz}$), achieving $1.82\times$ and $1.76\times$ speedups over the single-GPU serial and dual-stream baselines, respectively.
These gains also generalize to GR00T N1.6, which achieves a $74.41\,\mathrm{ms}$ cycle ($13.44\,\mathrm{Hz}$, $1.40\times$ over the serial baseline).

As shown in the breakdown in \textbf{Fig.~\ref{fig:evaluation-summary}(a)}, the largest performance gain comes from rank-partitioned concurrency~(c), which enables effective overlap between VLM and AE execution.
Building on this concurrency, the DQ-aware dataflow~(d) and the input-preloading microarchitecture~(e) further shorten the overall cycle by alleviating shared-bus contention.

\textbf{Fig.~\ref{fig:evaluation-summary}(b)} compares the energy per AE output. For $\pi_{0.5}$, the full design uses an estimated $5.32\,\mathrm{J}$ per output versus $13.42\,\mathrm{J}$ for the measured single-GPU serial baseline, a $2.52\times$ ($60.4\%$) reduction. The estimate combines synthesized PIM logic power (ASAP7 at $533\,\mathrm{MHz}$), Micron IDD-based DRAM power models, and a GPU power proxy.

\subsection{Discussion: Decoupling the VLM and AE}
\label{sec:evaluation-c}

The heterogeneous architecture of \sys{} naturally supports decoupling the VLM and the AE. With suitable action fine-tuning algorithms~\cite{eaglevla,duocore_fs}, the VLM can refresh the KV cache at a lower rate while the PIM runs AE inference at a much higher rate, achieving truly asynchronous execution.

On a single GPU, such decoupling is inefficient. In the decoupled dual-stream mode, the two loops contend for the same Thor, so the AE runs at only $5.07\,\mathrm{Hz}$ and the VLM refreshes the cache at $10.14\,\mathrm{Hz}$. Adding GPU resources does not change the AE's memory-bound nature: in the two-GPU mode, which removes all contention, the VLM reaches its standalone rate of $14.97\,\mathrm{Hz}$, but the AE peaks at only $13.57\,\mathrm{Hz}$.

In contrast, decoupled execution on \sys{} runs the AE at about $14.57\,\mathrm{Hz}$, $2.87\times$ the decoupled dual-stream rate and higher than the two-GPU mode, while the VLM still refreshes at about $12.56\,\mathrm{Hz}$. This is $16.1\%$ lower than in the two-GPU mode, where the VLM has a dedicated Thor, and $23.9\%$ higher than in the decoupled dual-stream mode. \textbf{Fig.~\ref{fig:evaluation-summary}(c)} also reveals a trade-off that arises only under full decoupling. In the coupled setting of Section~\ref{sec:evaluation-b}, where each AE output consumes the latest KV cache, input preloading (e) is strictly faster than streaming inputs (d), at $77.68\,\mathrm{ms}$ versus $83.57\,\mathrm{ms}$ per cycle. Once the two loops run independently, neither configuration dominates. With streaming inputs, the AE reaches a higher $17.60\,\mathrm{Hz}$, but its interleaved transfers limit the VLM to $10.45\,\mathrm{Hz}$. Preloading instead returns contiguous DQ windows to the GPU and favors the VLM refresh rate. Decoupled execution thus opens a design space between context freshness and action frequency, which \sys{} can explore by selecting the dataflow.

\section{Conclusion}
\label{sec:conclusion}

This paper presents \sys{}, a GPU--LPDDR5X-PIM system that overlaps VLM execution on the GPU with AE computation in PIM for edge VLA inference. Rank-level partitioning keeps every channel available to the GPU, the DQ-aware dataflow reduces the AE's DQ traffic, and the input-preloading microarchitecture consolidates the PIM transfers into contiguous GPU access windows. Overall, \sys{} achieves a $1.82\times$ speedup and a $2.52\times$ energy reduction over the serial GPU baseline. As embodied intelligence models scale up, their memory-bound components will further strain edge memory bandwidth, making heterogeneous GPU--PIM systems such as \sys{} increasingly essential.

\end{document}